\documentclass[journal]{IEEEtran} 
\IEEEoverridecommandlockouts
\usepackage[T1]{fontenc}
\usepackage[utf8]{inputenc}
\usepackage{microtype}
\usepackage{amsmath, amssymb}
\DeclareMathOperator*{\argmax}{arg\,max} 

\usepackage{graphicx}
\usepackage{cite}
\usepackage[hidelinks]{hyperref}
\usepackage{enumitem}
\usepackage{algorithm}
\usepackage{algpseudocode}
\usepackage{caption}
\usepackage{xcolor}
\usepackage{multirow}
\usepackage{multicol}
\usepackage{tikz}
\usetikzlibrary{trees}
\usepackage{xurl}
\setlist{leftmargin=*, itemsep=.25em}

\title{CAMERA: Cyber Attack ModEling and Risk Analysis for Power Grids with Distributed Energy Resources}

\author{
\IEEEauthorblockN{Md Taef Uddin Nadim$^*$\thanks{*Authors contributed equally. Fabiha Neaz performed the work when she was with the University of Arkansas.}, Fabiha Neaz$^*$, Fred Felizco, Zach Harris, Qinghua Li, Roy A. McCann, Chris Farnell}
\IEEEauthorblockA{
University of Arkansas \quad \quad
\{nadim, fneaz,  frfelizc, zcharris, qinghual, rmccann, cfarnell\}@uark.edu}\\
\IEEEauthorblockN{Yung Ryn Choe} \quad
\IEEEauthorblockA{Sandia National Laboratories \quad yrchoe@sandia.gov}\\
\IEEEauthorblockN{Jinan Zhang} \quad
\IEEEauthorblockA{Eaton Corporation \quad jinanzhang@eaton.com}
}

\begin{document}
\maketitle

\begin{abstract}
Distributed Energy Resources (DERs), including small scale generation, storage, and controllable loads, are increasingly integral to modern electric distribution systems. While compromise of individual DER devices may only have localized effects, coordinated exploitation at scale can threaten grid stability. Thus, it is crucial to study the impact of large-scale attacks in DERs to grid operations and identify high-risk attack scenarios for countermeasure planning purposes. However, this is challenging because there are too many possible attacks. This work develops a tractable, vulnerability-driven Cyber Attack ModEling and Risk Analysis (CAMERA) framework to model, analyze the risk of large-scale attacks in DERs and identify high-risk attack scenarios. It integrates (i) a vulnerability based attack model and attack space exploration algorithm that effectively prune the large attack space, (ii) a cyber-physical power grid co-simulation environment tailored to DER communication and control, and (iii) a risk analysis pipeline that quantifies physical system impact under vulnerability-guided adversarial behaviors. We introduce a Greedy Walk with Acute Back-off Algorithm (GWABA) to efficiently and effectively identify high-risk attack scenarios. Experimental evaluations show that our solution can identify close-to-highest risk attack scenarios at very low computation cost. 
Our work yields an open-source toolkit for operators to understand when DER attacks become operationally significant and which vulnerabilities deserve high-priority mitigation to reduce the cyber security risk. 
\end{abstract}


\section{Introduction}


Distributed Energy Resources (DERs)\footnote{In this work, we adopt the definition of DERs from a U.S. Department of Energy report \cite{doe2022dersec}: ``they are small-scale power generation, flexible load, or storage technologies (typically from 1 kilowatt to 10,000 kilowatts) that can provide an alternative to, or an enhancement of, the traditional electric power system. These can be located on an electric utility’s distribution system, a subsystem of the utility’s distribution system, or behind a customer’s meter.''} consist of many energy generation, storage, and load devices such as solar panels and wind turbines that, while each being small in the capacity, collectively comprise a significant power grid component. In recent years, DERs have continuously increased their penetration in the power grid. In 2024, solar energy and wind energy comprise 7\% and 8\% of the global electricity generation, respectively \cite{graham2025energyreview}. In some distribution grids, their penetration is even higher \cite{CASIO_Solar}. 

Similar to other power grid components, DERs face an increasing number of cyber threats, as evidenced by recent cyber incidents \cite{sobczak2019spower, csoonline2024solarview, walton2019utilitydive }. While attacks against a single DER device (e.g., a solar inverter) or a small number of DER devices may only cause minor influences to the asset owner or operator, when attacks reach a certain scale, the stability of power grid operations is impacted and they become a major concern for grid operators. Unfortunately, to the best of our knowledge, there is little work dedicated to large-scale attacks in DERs.
Currently, it is still not well understood how large-scale attacks in DERs influence grid stability and how to identify high-risk attack scenarios. Such understanding is very critical for security operators to plan ahead and take risk-informed mitigation measures before attacks happen.

To this end, this paper focuses on large-scale attacks in DERs, and attempts to answer the following question for the security operators of DER-connected distribution grids: \textit{how to systematically assess the risk of large-scale cyber attacks in DERs to power grid operations and identify high-risk attack scenarios to inform risk-aware mitigation?} This problem is nontrivial. The first challenge is that theoretically there is an almost infinite number of possible ways that DER systems might be attacked. It is infeasible to traverse all the possible attack scenarios, assess their impact to grid operations one by one, and identify high-risk attacks. Hence, a more tractable approach is needed to model large-scale attacks. The second challenge is how to efficiently assess the physical impact of cyber attacks in DERs to grid operations. Power grid simulators are currently used to simulate the impact, but the computation cost of running power grid simulations is high, and hence such simulations should be minimized for efficiency reasons. 


To address these challenges, we design a novel Cyber Attack ModEling and Risk Analysis framework (dubbed \textit{CAMERA}) that integrates cyber threat modeling and cyber-physical power grid co-simulation in a cost-efficient and effective way with the goal of identifying the highest-risk attack scenario as well as its impact to grid operation. Considering that many real-world attacks are caused by software (including firmware) vulnerabilities, our idea is to model cyber threats in DERs based on software vulnerabilities. An adversary is assumed to be able to compromise a certain number of vulnerabilities one by one in an attack campaign. This number represents a key parameter to model the capability of the adversary. Devices with these vulnerabilities are considered compromised, and will deviate from their normal behaviors, impacting power grid operations. 
The misbehavior of a compromised device is determined by the properties of corresponding vulnerabilities that have been used to compromise the device. For example, if a device was compromised with a vulnerability that affects integrity, this device might forge sensor readings, whereas a device compromised with a vulnerability that only affects confidentiality might not directly interfere with grid operations. Given a possible attack campaign (as represented by the set of vulnerabilities compromised), the compromised devices and their possible malicious behaviors as determined by the vulnerability properties will then be input to a cyber-physical co-simulator to simulate the impact of this campaign to power grid operations. Theoretically, by traversing all possible attack campaigns in this process, it is easy to identify the highest-risk campaign. However, due to the many vulnerabilities that a DER system has, there are too many possible campaigns to consider. Moreover, each campaign needs to call the cyber-physical co-simulation, which takes nontrivial time, making the total time cost impractical. 
To solve this problem, we devise a novel randomized approximation solution that efficiently explores the large attack campaign space through a Greedy Walk with Acute Back-off Algorithm (GWABA) along the direction of increasing the risk of the explored attack campaigns.

This paper's main contributions are summarized as follows:
\begin{itemize}
    \item First, we introduce a scalable vulnerability-aware threat modeling and risk analysis framework CAMERA for assessing large-scale attacks in DERs. This framework uses software vulnerabilities to guide exploration of attack campaigns and characterize the misbehavior of compromised devices, and uses cyber-physical co-simulation to evaluate an attack campaign's physical impact to power grid operations, providing a tractable way for identifying high-risk attack campaigns.
    \item Second, to efficiently explore the large space of attack campaigns with least invocation of cyber-physical power grid co-simulations, we design a randomized approximation solution - Greedy Walk with Acute Back-off Algorithm (GWABA), which can effectively identify close-to-highest risk attack campaigns at very low cost (i.e., with a very small number of co-simulations).
    \item Third, we develop a cyber-physical co-simulation approach for power grids that incorporates the effect of compromised devices into grid simulations. We also implement the approach in both OpenDSS and Typhoon Hardware-in-the-Loop (HIL) simulators.
    \item Fourth, we comprehensively evaluate the solution's effectiveness in finding the highest-risk attack campaign and the solution's computation efficiency with simulations based on a realistic solar farm configuration. 
    \item Fifth, the developed toolkit will be be released as open source software \cite{CAMERA_repo}.
    
\end{itemize}

This paper is organized as follows. Section \ref{sec:literature} reviews related work. Section \ref{sec:preliminary} introduces background. Section \ref{sec:methodology} describes our approach. Section \ref{sec:evaluation} presents evaluation results. The last section concludes this paper.


\section{Related Work}\label{sec:literature}

Cyber threat modeling and risk analysis \cite{Verreydt2025RuntimeThreat, song2025gat, 9766588, 10149069, kuikkanetwork2025} in the power grid has been studied in the literature. In this section, we review them along two complementary research directions: (i) attack graph–based modeling and vulnerability-driven cyber risk analysis; and (ii) cyber–physical risk integration. We highlight their core assumptions, strengths, and inherent limitations in the context of DER-integrated distribution systems.

\begin{table}[htbp]
\caption{Comparison of Related Work with Our Approach}
\label{tab:comparison}
\centering
\begin{tabular}{|l|c|c|c|c|}
\hline
\textbf{Work} & \textbf{Vulnerability} & \textbf{Attack Path} & \textbf{Cy.-Phy. Co-} & \textbf{Physical} \\
 & \textbf{Driven} & \textbf{Exploration} & \textbf{Simulation} & \textbf{Impact} \\
\hline
\cite{3055308} & Yes & Partial & No & No \\
\hline
\cite {gamarra2019modeling} & Yes & Partial & No & No \\
\hline
\cite{11535040} & Yes & Partial & No & No \\
\hline
\cite{5936075} & Yes & Partial & No & No \\
\hline
\cite{WANG2013158} & Yes & Yes & No & No \\
\hline
\cite{Bi2021KMaxProb} & Yes & Yes & No & No \\
\hline
\cite{7020142} & Yes & Yes & No & No \\
\hline
\cite{8632318} & Yes & No & Partial & Conceptual \\
\hline

\cite{cybersage} & Partial & No & Conceptual & Indirect \\
\hline

\textbf{Ours} & \textbf{Yes} & \textbf{Yes} & \textbf{Yes} & \textbf{Yes} \\
\hline
\end{tabular}
\end{table}

\paragraph{Attack Graphs and Vulnerability-Driven Cyber Risk Analysis}
These work address coordinated, multi-step cyber campaigns using attack-graph analytics and vulnerability-driven models. Nicol et al.~\cite{7020142} introduce a weighted vulnerability multigraph using the Common Vulnerability Scoring System (CVSS) score as the weight to model stepping-stone attacks and demonstrate that minimum-cost attack-path computation becomes NP-hard when the exploitation costs depend on attack history. To address scalability, they resort to Monte Carlo attack path sampling rather than exhaustive enumeration. However, because the method relies on repeated random trials that may or may not converge to the most consequential attack campaign, it still needs a large number of random samples to find a highly accurate approximation to the optimal solution.  
In contrast, our GWABA algorithm is not purely random, but probabilistically gears the search toward higher-risk attack campaigns, and hence is more efficient.

Subsequent work by Nguyen et al.~\cite{3055308} extends classical attack graphs with uncertainty-aware reachability analysis, bounding the probability that an attacker can compromise critical assets under incomplete vulnerability information. Gamarra et al.~\cite{gamarra2019modeling} further formulate constrained attack path computation as an Adjacent Quadratic Shortest Path Problem, enabling efficient computation of optimal vulnerability-driven attack paths under multi-criteria constraints. While these approaches are explicitly vulnerability-driven, they remain purely cyber-centric; they do not integrate cyber–physical co-simulation or quantify physical system impacts as we do.

\paragraph{Toward Cyber–Physical Risk Integration}
Several efforts attempt to conceptually bridge cyber intrusion modeling and physical infrastructure risk. Nicol et al.~\cite{8632318} incorporate coordinated attacks on multiple actuators and associate cyber compromise states with infrastructure damage costs, but show that path-based cyber risk metrics become computationally infeasible when extended to such settings, motivating protection-oriented optimization instead of attack-path enumeration. Similarly, CyberSAGE~\cite{cybersage} proposes a workflow-oriented security assessment framework that constructs security argument graphs combining system topology, attacker models, and process workflows. While explicitly targeting cyber–physical systems and power-grid use cases, CyberSAGE evaluates abstract workflow availability rather than exploring attack paths or performing physics-based impact analysis. As emphasized in a high-level framework~\cite{2899025}, there is a recognized need to couple cyber access metrics with physical performance indices, but existing work largely fall short in incorporating the impacts to physical systems.


Our work addresses these gaps by integrating \emph{vulnerability-driven cyber threat modeling}, \emph{efficient attack-path exploration}, and \emph{cyber–physical co-simulation} into a unified framework tailored to DER-rich distribution grids. 
This integration enables proactive, operator-facing risk assessment grounded in both adversarial feasibility and physical system consequences. 

Table~\ref{tab:comparison} compares our work to prior studies across key dimensions of DER cyber threat modeling and risk analysis.

\section{Overview}\label{sec:preliminary}

\subsection{DER Network Topology}

\begin{figure}[htbp]
    \centering
    \includegraphics[width=0.48\textwidth]{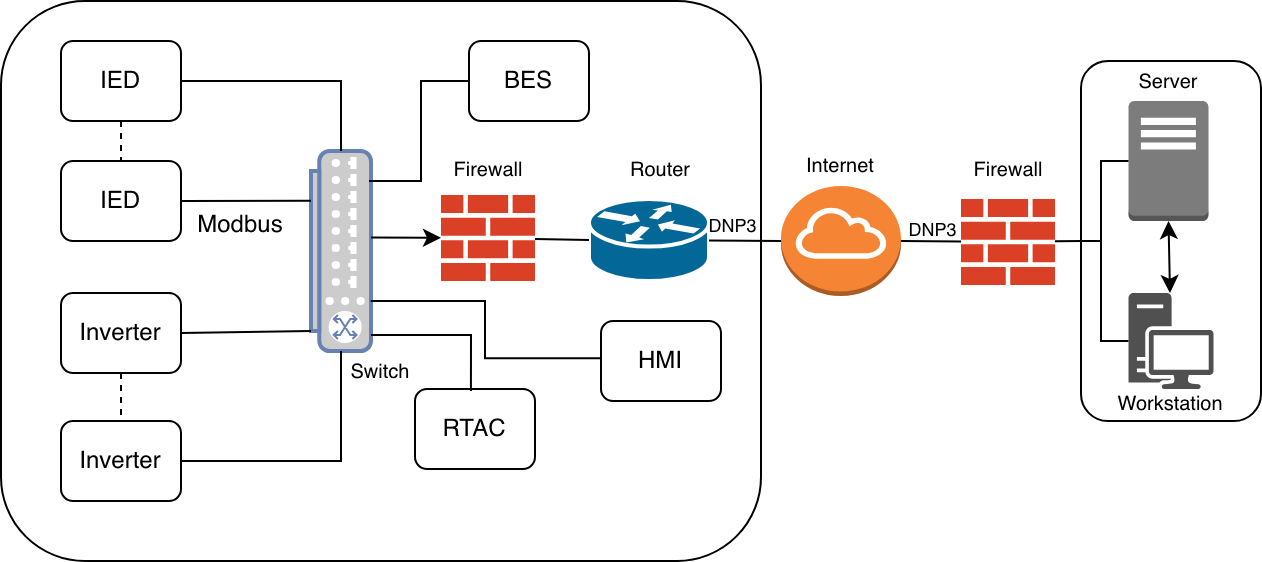}
    \caption{DER Network Topology}
    \label{fig:der_network}
\end{figure}

Figure~\ref{fig:der_network} illustrates the DER network architecture considered in this study, which is modeled after a real-world solar farm network. A typical DER site (in this paper, a DER site refers to a solar farm) includes multiple intelligent electronic devices (IEDs) for protection and control, grid-tied inverters for energy conversion, Battery Management Systems (BESs), a real-time automation controller (RTAC) that aggregates signals and enforces control logic, and a human–machine interface (HMI) workstation for local engineering access. These components are interconnected through a managed Ethernet, which supports real-time communication, monitoring, and control functions.

The onsite network is connected to the remote control center via a wide-area network, but it is protected from the control center network by a site firewall. 
At the control center side, there are servers that host the Energy Management System (EMS) and other services, as well as workstations for operators to work on, all of which reside in a zone protected by a firewall in the control center.

Within the DER site network, southbound communication from the HMI or RTAC to field devices remains entirely inside the site firewall. Northbound telemetry and supervisory control traffic is handled by the RTAC and routed through the firewall and router toward the EMS server in the control center. 

In addition to operational traffic, several components including the RTAC, switch, router, and firewall expose management interfaces such as SSH, HTTPS, or vendor-specific consoles. These services are accessible from the HMI and, in some configurations, remotely via a jump host or virtual private network (VPN), making them important potential entry points for attacks.


\subsection{Cyber Threat Modeling}
Devices in the DER system run various software, and software has vulnerabilities, which are a major attack vector for an adversary to breach into a system. Each device has a set of software running on it, and each software has zero, one, or multiple vulnerabilities at any time point. In a real system, security operators dynamically monitor vulnerabilities in their assets and install patches or deploy alternative mitigation measures to remediate vulnerabilities. However, there are usually months of delays in remediating known vulnerabilities. Thus, the active vulnerabilities (i.e., vulnerabilities not patched or remediated yet) in a device and in a DER system dynamically change with time.   

Given the vendor, name, and version of software, its vulnerabilities can be identified from the vendor feeds and/or public databases like the National Vulnerability Database (NVD) \cite{nvd}. If a device has active vulnerabilities, it might be compromised through exploiting the vulnerabilities, and become under the adversary’s control. Then it might misbehave from its normal functions. The scope of misbehavior depends on the vulnerability’s impact on confidentiality, integrity and availability, which is specified by its CVSS vector string. Generally speaking, we consider the following malicious manipulations of device behaviors when applicable: forgery of data, forgery of control commands, and denial of service (i.e., the device does not perform its intended function). These attack behaviors affect DER and even power grid operations, which will be evaluated by the cyber-physical co-simulation platform developed for the power grid.

As to the capability of an adversary, it is reasonable to assume that one adversary, either an individual or an organization, can only compromise a limited number of vulnerabilities at the same time (denote this number by $N$). One reason is that it is difficult to exploit vulnerabilities in the real world, due to the typical security protection measures deployed at electric utilities, such as firewalls, intrusion detection/prevention systems, and other security measures. It usually takes some time to penetrate into a system. Another reason is that most known vulnerabilities are patched or remediated in other ways within months, and then they cannot be exploited. Within the active time window, it is difficult for one adversary to compromise a large number of vulnerabilities. 

To make the problem more tractable, we assume that in one attack campaign the adversary compromises the $N$ vulnerabilities one by one, forming a compromised vulnerability chain. Our objective is to find the vulnerability chain with the highest risk, which is modeled as the product of the chain's exploitation likelihood and its physical impact to grid operations.

To analyze and simulate potential attack scenarios in the DER network, we use a graph based modeling approach. We represent the DER system as a directed graph $G = (V, E)$ where each node $v \in V$ represents a vulnerability and each directed edge $(u \rightarrow v) \in E$ denotes reachability between vulnerabilities. An edge exists from $u$ to $v$ if the adversary can reach a device in the DER network that has vulnerability $v$ from a device that has been compromised through vulnerability $u$. For convenience, we refer to this graph as the Vulnerability Reachability Graph (VRG). Each node $v$ is assigned a likelihood score $\ell(v) \in (0, 1]$ that reflects how easily the vulnerability can be exploited. In implementation, this score could use the CVSS score or any other metric depicting vulnerabilities' likelihood of being exploited such as the dynamic risk proposed in \cite{zhang2020scheduling}. The impact is evaluated at the vulnerability chain level, where each chain $P$ has an associated impact value $I(P) \geq 0$ estimating the operational consequence when all vulnerabilities in the chain are successfully exploited by an adversary and all the corresponding vulnerable devices are compromised by the adversary.

More formally, the goal is to find the vulnerability chain $P^*$ that has the highest risk to power grid operations. Let $L(P)$ denote the aggregate likelihood of the entire chain $P$ being compromised, $L(v)$ denote the likelihood of vulnerability $v$ being compromised, and $v_1$, $v_2$, ..., $v_N$ denote the vulnerabilities in $P$. Assuming the compromises of different vulnerabilities are independent to make the problem formally tractable, we have $L(P) = \prod_{i=1,...,N} L(v_i)$. Then the problem is formulated as follows:
\begin{equation}
    P^* = \argmax_{P} L(P) \cdot I(P)
\end{equation}

The problem is not easy to solve for two reasons. First, the number of possible vulnerability chains is very large. For a system with $M$ active vulnerabilities, the number of possible chains is given by $\binom{M}{N}$, which increases exponentially with $M$ and $N$. Second, for each possible vulnerability chain, we need to run a power grid simulation to obtain the chain's impact to grid operations. Each simulation takes some time to run, which will make the total time cost very high. Thus, an efficient yet effective solution is needed.



\subsection{The CAMERA Framework}
\begin{figure}[htbp]
    \centering
    \includegraphics[width=0.48\textwidth]{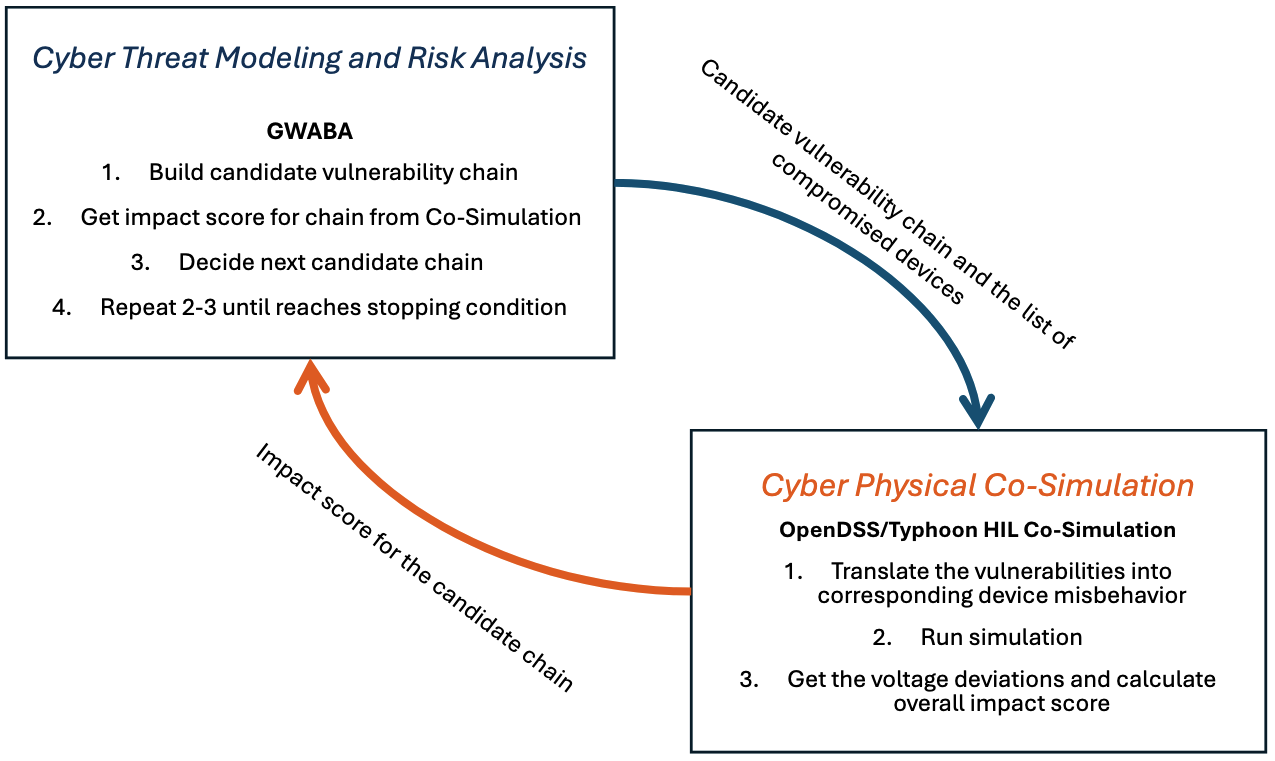}
    \caption{Overview of the CAMERA Framework}
    \label{fig:methodology_overview}
\end{figure}

Figure~\ref{fig:methodology_overview} illustrates the overall methodology, which integrates two tightly coupled components: (i) a vulnerability-based cyber threat modeling and risk assessment module that models the DER system into a directed VRG and explores vulnerability chains with the GWABA algorithm to find the highest-risk chain, and (ii) a cyber-physical co-simulation platform that obtains each vulnerability chain's physical impact through power grid simulations. During execution, the GWABA algorithm iteratively searches candidate vulnerability chains and gets their physical impact score from the cyber-physical co-simulation, refining its exploration until the algorithm ends. The power grid simulation can be done with any available simulator. In this paper, we mainly implement it using OpenDSS for its efficiency, and also use a Typhoon HIL implementation to validate our solution's performance across multiple simulators. 

\section{The Greedy Walk with Acute Back-off Algorithm (GWABA)}\label{sec:methodology}


Due to the exponential growth of possible vulnerability chains, we propose a computationally efficient yet effective  search strategy to find an approximate solution that is close to the optimal vulnerability chain without exhaustively enumerating the entire search space.

\begin{figure}[t]
  \centering
  \resizebox{\columnwidth}{!}{%
    \begin{tikzpicture}[
      level distance=1.1cm,
      every node/.style={circle, draw, minimum size=5.5mm, inner sep=1pt, font=\scriptsize},
      edge from parent/.style={draw},
      level 1/.style={sibling distance=2.6cm},
      level 2/.style={sibling distance=1.0cm}
    ]
    \node {Start}
      child { node {v2}
        child { node {v5} }
        child { node {v6} }
        child { node {v7} }
      }
      child { node {v3}
        child { node {v8} }
        child { node {v9} }
        child { node {v10} }
      }
      child { node {v4}
        child { node {v11} }
        child { node {v12} }
        child { node {v13} }
      };
    \end{tikzpicture}%
  }
  \caption{An example 3-Level Vulnerability Reachability Tree}
  \label{fig:tree}
\end{figure}
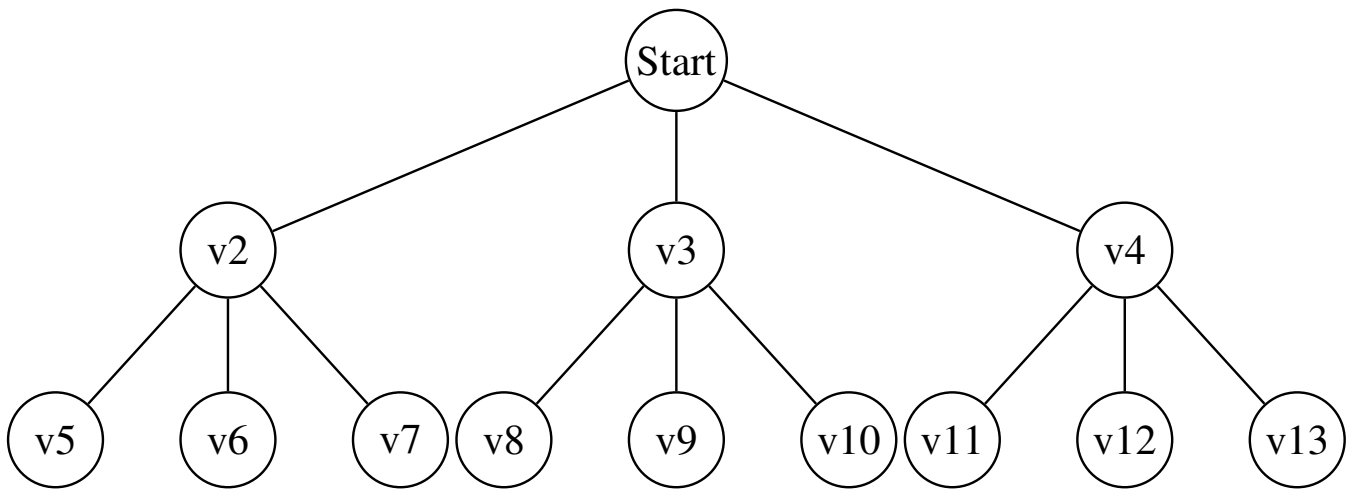

\subsection{The Algorithm} 
The GWABA algorithm operates over a hierarchical tree structure rooted at a virtual vulnerability labeled as $Start$, as illustrated in Figure \ref{fig:tree}. The tree has $N$ levels, excluding the root. Each path from the root to a leaf represents a possible vulnerability chain with $N$ active vulnerabilities (excluding the virtual root). The tree is constructed from the VRG as follows: 1) all vulnerabilities are added as the children of the root; 2) for each inner node $u$ of the tree (inner node means the node is not the root or a leaf node), if there exists an edge $u \rightarrow v$ in the VRG and $v$ has not appeared in the path from the root to $u$, $v$ is added as a child of $u$ in the tree. The Step 2 above repeats until no child is available or the corresponding tree branch reaches level $N$. After the tree is constructed, one vulnerability might appear in multiple branches, but no vulnerability will appear multiple times in any single tree path from the root to a leaf. 

The GWABA algorithm is shown in Algorithm \ref{alg1}. At the high level, it starts with greedily choosing a path based on the exploitation likelihood of vulnerabilities in the path; i.e., choosing the first node as the one with the highest likelihood among the root's children, choosing the second node as the one with the highest likelihood among the first node's children, and so on until $N$ nodes are chosen and the full path is constructed. Then the algorithm calls the co-simulation to get this path's physical impact to grid operations. Combining the path's aggregate likelihood and impact, a risk score is derived. This path and its risk score are labeled as the current optimal path. Since other paths that have lower likelihood might have higher impact and hence higher risk, the algorithm continues to explore other paths. This exploration is done at $N$ levels corresponding to the $N$ vulnerabilities in the initial path in a bottom-up style. It first explores the subspace associated with the siblings of the leaf node (i.e., the $N^{th}$ node) in the path. This is done by choosing the sibling with the highest likelihood and greedily choosing its descendants in the subspace similar to how the initial greedy path is chosen in the full space. If this path has a higher risk than the current optimal, it is labeled as the new current optimal, and the exploration of this subspace continues by choosing the next highest-likelihood sibling and its descendants; otherwise, the exploration of this subspace stops, and the algorithm backs off to the upper level, i.e., Level $N-1$. Then it explores the subspace associated with the siblings of the $(N-1)^{th}$ node in the initial greedy path, using the same approach as the one for exploring Level $N$. This process continues until the subspace associated with the siblings of the $1^{st}$ level is explored. Finally, the current optimal is returned as the discovered optimal path that has the highest risk.

\begin{algorithm}
\caption{Greedy Walk with Acute Back-off Algorithm}\label{alg1}
\small
\begin{algorithmic}[1]
\Require Vulnerability reachability tree with root $s$ constructed from the VRG; vulnerability chain length $N$
\Ensure Vulnerability chain $P^*$ maximizing the risk score $S(P)$
\Statex \textbf{Symbol definitions}
\Statex $\mathcal{S}(P)=\mathcal{L}(P)\cdot\mathcal{I}(P)$
\Statex $\mathcal{I}(P)$: physical impact of $P$ to grid operation
\Statex $\Gamma(x)$: sibling nodes of node $x$ in the tree

\vspace{0.6em}
\Statex \textbf{Main procedure}
\State $P \gets BuildGreedyChain(s, N, \{s\})$
\State $S^* \gets \mathcal{S}(P)$
\State $P^* \gets P$
\State $\mathit{ptr} \gets N$
\While{$\mathit{ptr} \ge 1$}
    \State $\mathit{Prefix} \gets P[1..\mathit{ptr}-1]$
    \State $\mathit{Sib} \gets \{u \in \Gamma(P[\mathit{ptr}]): u \notin \mathit{Prefix}\}$
    \State Sort $\mathit{Sib}$ in descending order of likelihood 
    \For{each $u$ in $\mathit{Sib}$}
        \State $P' \gets \mathit{Prefix} \cup \{u\}$
        \State $P' \gets ExtendGreedyChain(P', N)$
        \State $S' \gets \mathcal{S}(P')$
        \If{$S' > S^*$}
            \State $S^* \gets S'$ 
            \State $P^* \gets P'$

        \Else
            \State \textbf{break}
        \EndIf
    \EndFor
    \State $\mathit{ptr} \gets \mathit{ptr}-1$
\EndWhile
\State \Return $P^*$

\Statex \textbf{Function} BuildGreedyChain($x, N, \mathcal{B}$)
    \State $P \gets [x]$
    \While{$|P| < N$}
        \State $\mathcal{C} \gets \{c \in \textsc{Child}(P[|P|]) : c \notin \mathcal{B}\}$
        \If{$\mathcal{C} = \emptyset$}
            \State \textbf{break}
        \EndIf
        \State $c^* \gets \arg\max_{c \in \mathcal{C}} L(c)$
        \State Append $c^*$ to $P$
        \State $\mathcal{B} \gets \mathcal{B} \cup \{c^*\}$
    \EndWhile
    \State \Return $P$

\vspace{0.6em}
\Statex \textbf{Function} ExtendGreedyChain($P, N$)
    \State $\mathcal{B} \gets \textsc{Set}(P)$
    \While{$|P| < N$}
        \State $\mathcal{C} \gets \{c \in \textsc{Child}(P[|P|]) : c \notin \mathcal{B}\}$
        \If{$\mathcal{C} = \emptyset$}
            \State \textbf{break}
        \EndIf
        \State $c^* \gets \arg\max_{c \in \mathcal{C}} L(c)$
        \State Append $c^*$ to $P$
        \State $\mathcal{B} \gets \mathcal{B} \cup \{c^*\}$
    \EndWhile
    \State \Return $P$



\end{algorithmic}
\end{algorithm}


\subsection{A Walk-through Example}
\begin{figure}
    \centering
    \includegraphics[width=.75\linewidth]{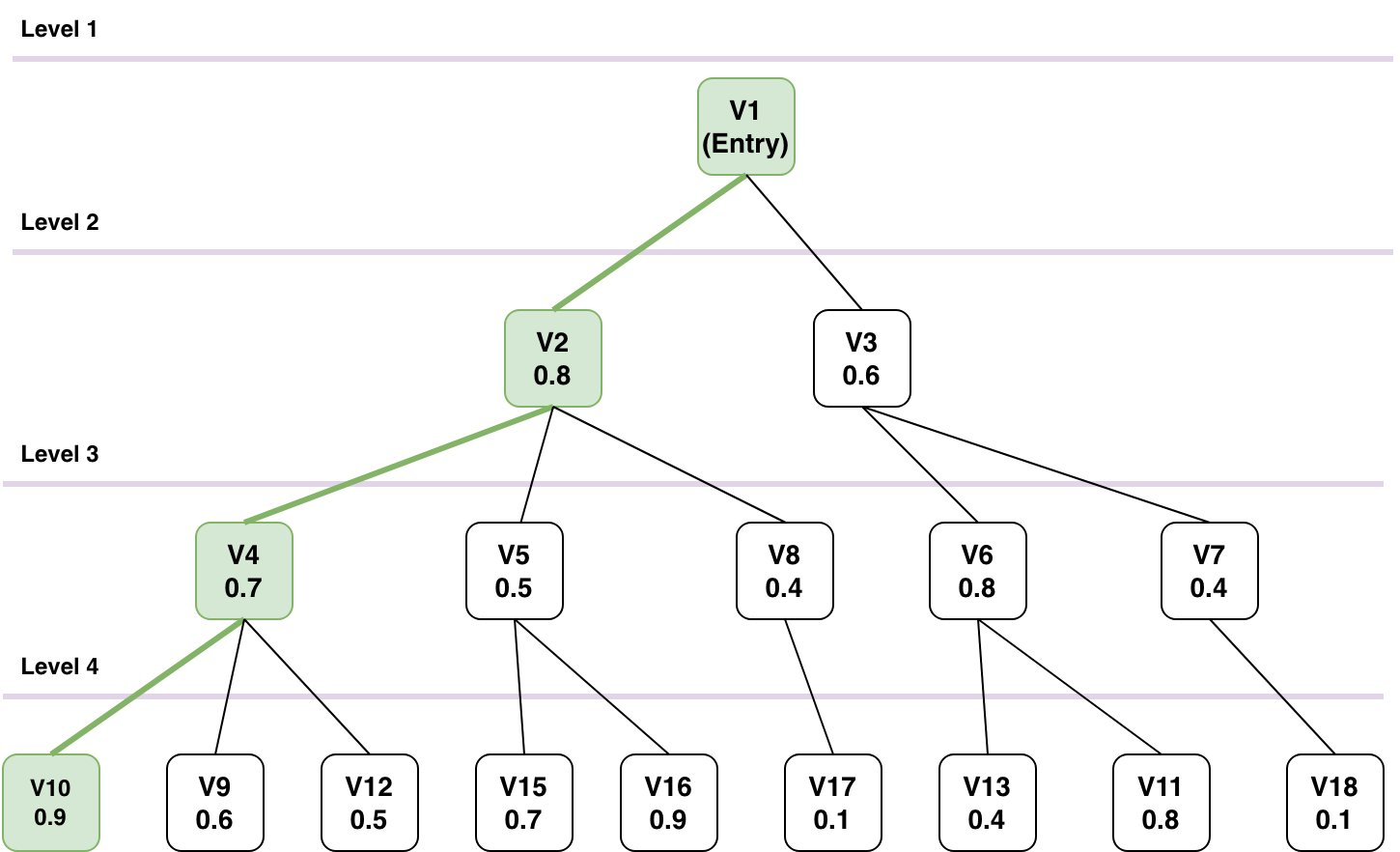}
    \caption{Step 1: Build an Initial Greedy Chain}
    \label{fig:step1}
\end{figure}

\begin{figure}
    \centering
    \includegraphics[width=.75\linewidth]{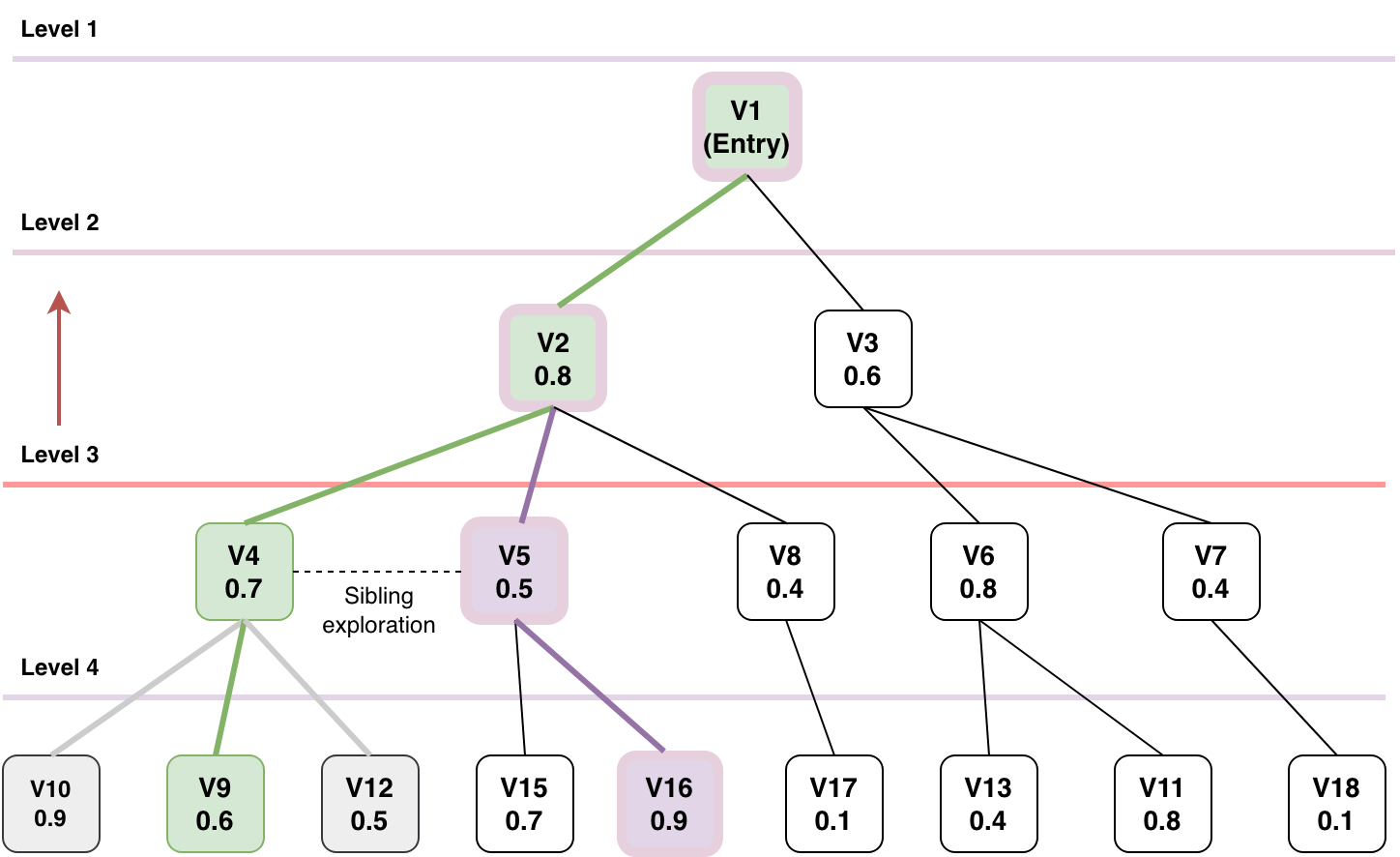}
    \caption{Step 3: Exploration at Level 3}
    \label{fig:step3}
\end{figure}

\begin{figure}
    \centering
    \includegraphics[width=.75\linewidth]{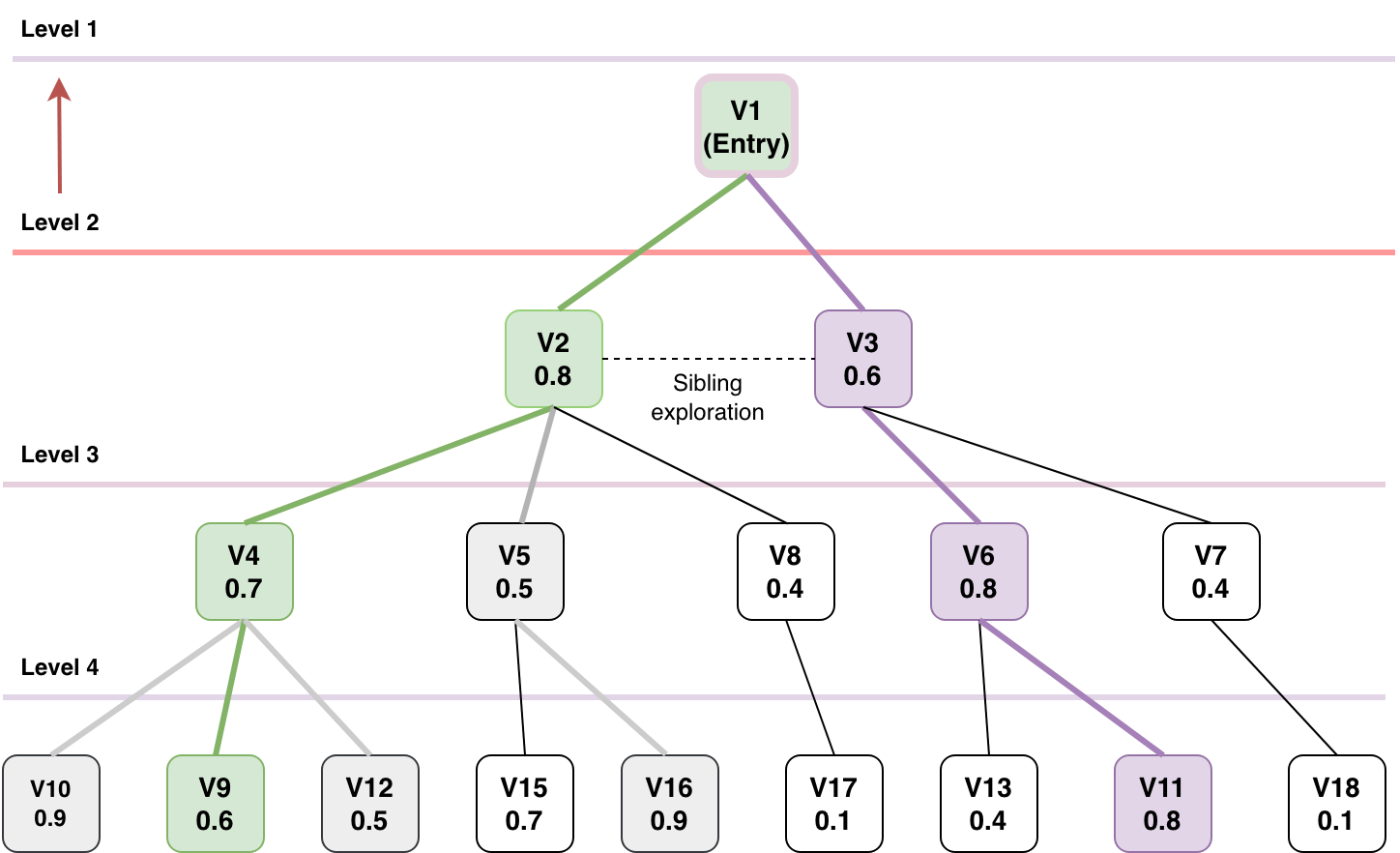}
    \caption{Step 4: Convergence at the root}
    \label{fig:step4}
\end{figure}

This section illustrates how the GWABA algorithm works through a concrete example. For simplicity and conciseness of presentation, we omit the virtual root $s$ and look at one sub-tree rooted at node $V1$, a child of $s$. The example is illustrated in Figures \ref{fig:step1}-\ref{fig:step4}.

\subsubsection{Step 1: Build an Initial Greedy Chain} The algorithm begins by constructing an initial chain from the entry point to the chosen maximum depth level. At each level, the algorithm selects the child with the highest likelihood score. Starting from V1 at Level 1, the algorithm examines the children V2 ($L=0.8$) and V3 ($L=0.6$), and selects V2 because it has the higher likelihood. At V2, the children are V4 ($L=0.7$), V5 ($L=0.5$), and V8 ($L=0.4$), so the algorithm selects V4. At V4, the children are V10 ($L=0.9$), V9 ($L=0.6$), and V12 ($L=0.5$), so the algorithm selects V10. The resulting initial greedy chain $P$ is ``$V1 \rightarrow V2 \rightarrow V4 \rightarrow V10 $''. Then the devices that have vulnerabilities V1, V2, V4, and V10 are considered compromised. The algorithm calls the co-simulation to get the physical impact score $I(P)$ for this chain, and then calculates the risk score, $S^* = L(P) \times I(P)$. This becomes the current optimal path (i.e., $P^* = P$), and the algorithm pointer remains set at Level 4, the maximum depth.

\subsubsection{Step 2: Exploration at Level 4}

\begin{figure}
    \centering
    \includegraphics[width=.75\linewidth]{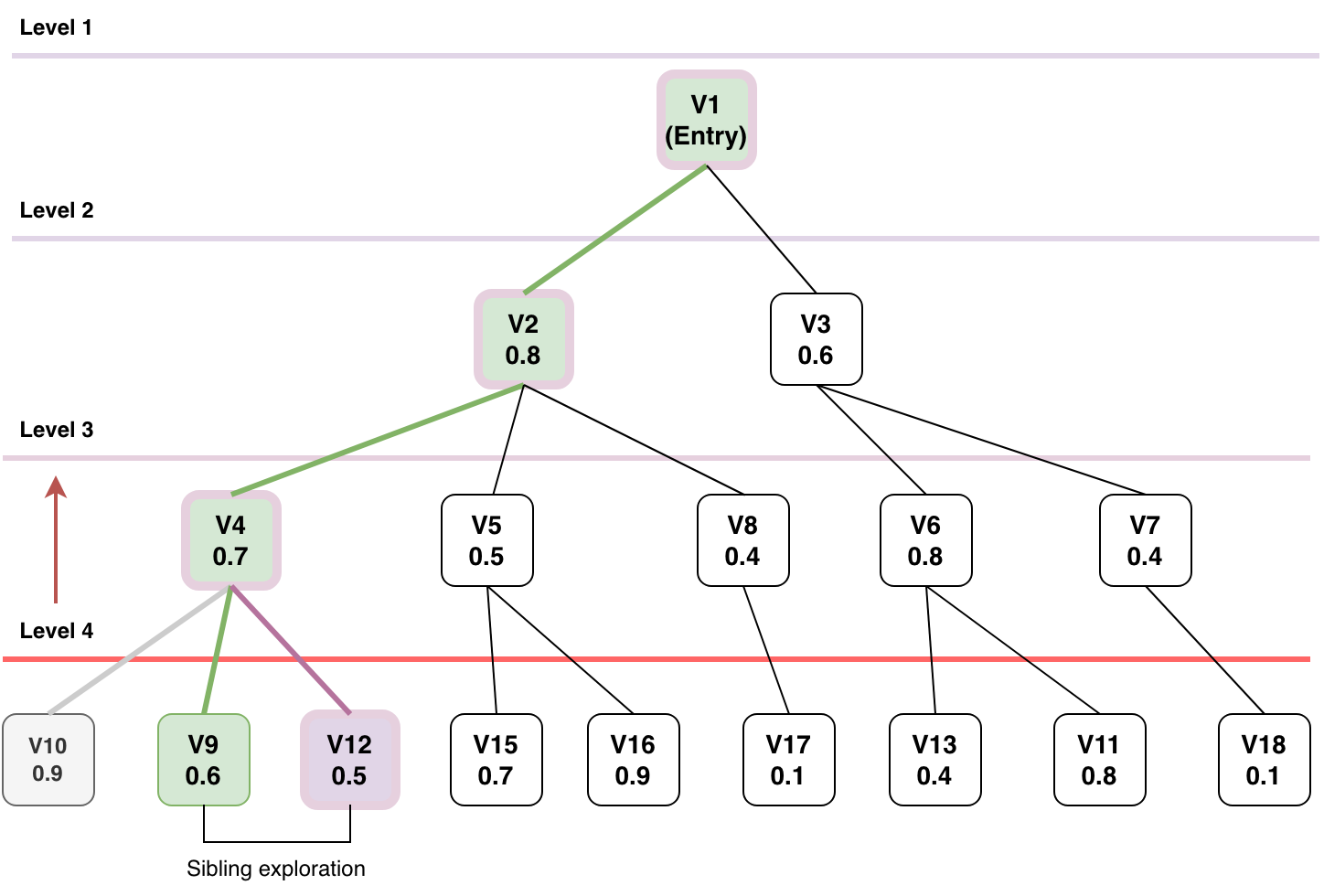}
    \caption{Step 2: Exploration at Level 4}
    \label{fig:step2}
\end{figure}

The algorithm now begins the sibling exploration, starting from Level 4 where the pointer is currently located after Step 1 (denoted by red line at Figure \ref{fig:step2}). The current node at Level 4 is V10. The siblings of V10, i.e., the other children of V4 are V9 and V12. The algorithm picks the best available sibling, which is V9 ($L=0.6$). It constructs the candidate path ``$V1 \rightarrow V2 \rightarrow V4 \rightarrow V9 $'' and calls the co-simulation to get its impact score. The resulting score $S'$ is compared against the current maximum risk $S^*$. In this case, $S'$ is greater than $S^*$, so an improvement is found. The algorithm sets this new chain as current optimal path and updates $S^*$ to be $S'$.

Since an improvement was found, the algorithm continues checking the next best sibling at Pointer Level 4, which is V12 ($L=0.5$). It constructs the candidate path  ``$V1 \rightarrow V2 \rightarrow V4 \rightarrow V12 $'' and evaluates it. This time, $S'$ is less than $S^*$, so no improvement is found. The algorithm then acutely backs off and moves up its pointer from Level 4 to Level 3. Now the pointer is at Level 3 (denoted by up arrow and red line in Figure \ref{fig:step2}).

\subsubsection{Step 3: Exploration at Level 3}

The current optimal path is ``$V1 \rightarrow V2 \rightarrow V4 \rightarrow V9 $''. At Pointer Level 3, the current node is V4. The siblings of V4, which are the other children of V2, include V5 and V8.

The algorithm picks the best available sibling, which is V5 ($L=0.5$). It replaces V4 with V5 in the path to get the partial path ``$V1 \rightarrow V2 \rightarrow V5  $'', and then calls ExtendGreedyChain() to complete the path to the max depth. V5 has two children, V15 ($L=0.7$) and V16 ($L=0.9$), so the algorithm selects V16. The candidate path ``$V1 \rightarrow V2 \rightarrow V5 \rightarrow V16 $'' is then evaluated using co-simulation. The impact score $S'$ is less than or equal to the current $S^*$, which means no improvement is found, so the algorithm moves up from Pointer Level 3 to Level 2.

\subsubsection{Step 4: Convergence at the Root}

The current optimal path is still ``$V1 \rightarrow V2 \rightarrow V4 \rightarrow V9 $'', unchanged since no improvement was found at Pointer Level 3. The algorithm continues the back-off process to the upper level. Now the pointer is at Level 2.

At Level 2, the current node in the path is V2. The algorithm looks for siblings of V2, which are the other children of V1. The only sibling is V3 ($L=0.6$). The algorithm replaces V2 with V3 and extends greedily to the max depth. At V3, the children are V6 ($L=0.8$) and V7 ($L=0.4$), so the algorithm selects V6. At V6, the children are V13 ($L=0.4$) and V11 ($L=0.8$), so the algorithm selects V11. The candidate path ``$V1 \rightarrow V3 \rightarrow V6 \rightarrow V11 $'' is evaluated using the co-simulation. The score $S'$ is less than or equal to $S^*$, which means no improvement is found. Thus, the algorithm moves up to Level 1. Level 1 contains only the root node V1 of the considered sub-tree, which is the entry point. Since the root has no parent and therefore no siblings, the algorithm stops and returns the current optimal path as the final optimal path, i.e., ``$V1 \rightarrow V2 \rightarrow V4 \rightarrow V9 $''.

\section{Cyber Physical Co-Simulation}\label{sec:cosimulation}

This section outlines our cyber physical co-simulation approach that is used to evaluate the physical impact of a candidate vulnerability chain identified by the GWABA algorithm. 
The power grid simulation is mainly implemented using OpenDSS due to its computation efficiency. 
However, to show that our approach works across different simulators, we also implement a simulator using Typhoon HIL.

\subsection{OpenDSS Implementation}
The co-simulation platform that we integrate with the cyber-threat modeling and risk analysis module is OpenDSS, accessed through its Python API. OpenDSS is a power flow solver that computes voltage, current, and power values at all buses of an electrical distribution network.
To capture time-varying physical effects induced by cyber attacks, we employ an iterative power flow analysis over 24 hourly time steps. All experiments are conducted on a simulated IEEE 123-bus feeder, in which a single DER site is connected at Bus~108, a three-phase bus located far from the source. This placement maximizes observable impact by allowing voltage disturbances to propagate through a substantial portion of the feeder before reaching the substation.

\subsubsection{Attack Behavior Implementation}
Each vulnerability in a vulnerability chain is associated with certain devices. This allows the simulator to identify which devices are compromised through the vulnerabilities in the chain and exhibit misbehavior during the simulation. Each vulnerability carries integrity (I) and availability (A) flags from the CVSS vector string that indicate whether each property is intact (1) or compromised (0), determining how each compromised device will behave. In the code, when both integrity and availability are intact (I=1, A=1), the device operates normally. When availability is compromised while integrity remains intact (I=1, A=0), the affected device becomes non-functional. When integrity is compromised while availability remains intact (I=0, A=1), the device operates incorrectly due to false data or malicious commands. When both flags are compromised (I=0, A=0), the device experiences the combined effects of both attack types, representing the most severe case.


This integration enables a complete analysis pipeline where abstract attack sequences are translated into concrete physical consequences. The co-simulation reads each vulnerability's flag combination, applies the corresponding device misbehavior, and executes the power flow simulation. 

Table~\ref{tab:attack_vectors} summarizes the mapping between devices and their physical effects on OpenDSS when compromised.

\begin{table}[h]
\centering
\caption{Device Vulnerability and Physical Effects}
\label{tab:attack_vectors}
\scriptsize
\begin{tabular}{|p{1.2cm}|p{2.8cm}|p{2.8cm}|}
\hline
\textbf{Device} & \textbf{Cyberattack Effect} & \textbf{Physical Effect} \\
\hline
Protection IED & Rendered unavailable (A=0) & DER disconnects from grid \\
\hline
PV Inverter & False data/commands (I=0) & Invalid MPPT; Disruptive power factor \\
\hline
PV Inverter & Rendered unavailable (A=0) & Inverter disabled \\
\hline
Switch & Rendered unavailable (A=0) & BESS charging disabled \\
\hline
Battery & False data/commands (I=0) & Swap charge/discharge cycles \\
\hline
Battery & Rendered unavailable (A=0) & BESS disabled \\
\hline
RTAC & Rendered unavailable (A=0) & BESS disabled; PV zero power \\
\hline
HMI & False data/commands (I=0) & BESS swapped; PV on disruptive settings \\
\hline
\end{tabular}
\end{table}

\subsubsection{Impact Score}

Our impact metric quantifies the severity of an attack based on voltage deviations across the feeder. We use a total variance formula calculated as follows:

\begin{equation}
\text{IM} = \sum_{i=1}^{n} \sum_{t=1}^{T} \left( \frac{V_i(t) - V_{\text{ref}}}{V_{\text{ref}}} \right)^2, \quad |V_i(t) - V_{\text{ref}}| \geq 0.05 V_{\text{ref}}
\label{eq:impact_metric}
\end{equation}

This impact score is what the co-simulation module returns to the cyber threat modeling and risk analysis module. In this formula, only overvoltage readings where $V_i(t) \geq 1.05 V_{\text{ref}}$ and undervoltage readings where $V_i(t) \leq 0.95 V_{\text{ref}}$ are counted. The variable $V_i(t)$ represents the voltage reading at hour $t$ at bus $i$. For the 123-bus feeder, $V_{\text{ref}}$ is 4.16 kV. The squared deviation is calculated for each hourly data point over $T = 24$ hours, and these values are summed across all $n = 115$ connected buses in the feeder model. We chose a tolerance level of 5\% as a more sensitive alternative to the IEEE Standard 1547-2018 continuous operation range of 10\%, allowing us to capture moderate but operationally significant voltage excursions.

\subsection{Typhoon HIL Co-Simulation}
To validate the effectiveness of of our solution, we also developed a modified IEEE 123-bus feeder distribution system model that runs natively on the Typhoon HIL 606 real-time simulation platform. The primary modification from the standard IEEE 123-bus model is the integrations of DER site into Bus 108, with additionally two SEL-751 protection relays and an Ignition SCADA as authentic Operational Technology (OT) components. 

\section{Evaluations}\label{sec:evaluation}


\subsection{Experimental Setup}
The cyber threat modeling and risk assessment module was implemented on Windows 11 using Python 3.13.5 with NetworkX 2.3.3 for graph operations. It integrates with the OpenDSS and Typhoon HIL simulators via Python APIs. 

The DER network used in the experiments follows the configuration described in Section III. The network comprises sixteen devices organized across a solar farm site and the control center. The solar farm segment includes three IEDs, three inverters, two switches, an RTAC, an HMI, two battery energy storage systems, a firewall, and a router. The control center segment contains an Energy Management System (EMS) server, a workstation computer, and a separate firewall. We employed one additional IED in Typhoon HIL-based evaluation for its configurational requirements. 

In all simulations, we set $N=5$, meaning that any candidate attack chain originating from the entry point can include at most five vulnerabilities. The likelihood of vulnerabilities is generated following a uniformly random distribution within range $[0,1]$. Different random seeds were used in simulation runs to introduce controlled variability in the likelihood assignment across vulnerabilities and the distribution of the $I,A$ bits used in misbehavior/impact modeling. 


\subsection{Experiment Groups and Scenarios}

Five experimental groups were designed to evaluate the framework.

Group A presents OpenDSS-based evaluation using an HMI-centric attacker entry point, where the first compromised vulnerability in the chain is always associated with the HMI device. This is to simulate real-world scenarios where virus/malware enters the DER system via a USB drive (similar to what happened in Stuxnet) that a system operator plugs into the HMI machine. Vulnerability chains start at the HMI and can traverse to the Server and Workstation in the control center through substation-to-control-center communications. From the Server and Workstation, attacker can reach the Router, Firewall, and RTAC in the solar farm site through Supervisory Control and Data Acquisition (SCADA) communications. Switches connect exclusively with BES, meaning BES can only be reached through switches. All other devices including IEDs, Inverters, Switches, RTAC, HMI, Firewall, and Router are fully connected among each other since they are in the same Ethernet on the solar farm site. Group B uses a similar VRG like Group A; the only difference is the attacker entry point is now at the server and/or workstation in the control center instead of the HMI. This is to simulate real-world scenarios where an attack enters the workstation in the control center first similar to what happened in the 2015 Ukraine Power Grid Attack \cite{liang2017ukraine}. 

For Groups A and B, we consider four different vulnerability combination scenarios for thorough assessment of our approach.

\textbf{Scenario I (Multi Vendor):} We assign different vulnerabilities to devices of the same type, representing a diversified procurement strategy where same-type devices are purchased from different vendors, e.g., some inverters from Tesla and some from SMA. 

\textbf{Scenario II (Single Vendor):} We assign the same vulnerabilities to devices of the same type, representing common deployments where devices of the same type come from the same vendor, e.g., all inverters from SMA. 

\textbf{Scenario III (Shared Vulnerability):} This deployment introduces vulnerabilities that span across different device types, representing scenarios where common software/firmware/OS components create cross device exposure. For devices of the same type, they are from the same vendor.

For Scenarios I, II, and III, we assume full device compromise; i.e., once any vulnerability on a device is exploited, the device is considered entirely compromised. Consequently, neither the exploited vulnerability nor any other vulnerability associated with that device may appear again within the same vulnerability chain, as no further compromise of the device through alternative vulnerabilities is needed by the adversary.

\textbf{Scenario IV (Multi Vulnerability):} Each device is associated with a set of distinct vulnerabilities. Under this constraint, exploitation events are defined at the vulnerability level: each vulnerability may appear at most once within a vulnerability chain, while the same device may be revisited through different, previously unexploited vulnerabilities. A device is therefore not considered fully compromised until all vulnerabilities on it have been exploited. Until that point, it remains a valid target via its remaining vulnerabilities.

Table \ref{tab:mapping_consolidated} presents the different vulnerability assignments to devices in the scenarios.

Group C is the same as Group A except that it uses the Typhoon HIL implementation. 

Group D and E again evaluate the same scenarios of Groups A and B, respectively, but using a larger number of vulnerabilities to evaluate the performance of our approach in more complex DER networks. Specifically, each device has one additional vulnerability than scenario IV of Table \ref{tab:mapping_consolidated}, except switch and firewall. For these scenarios, the time needed to find the true optimal solution (which is needed to evaluate our approach against the optimal) is too long due to too many vulnerability chains to evaluate by the co-simulation. Thus, instead of calling the co-simulation, we use a Pareto distribution to generate the physical impact of each vulnerability chain. Here, the Pareto distribution is chosen to capture the heavy-tailed nature of physical consequences. Specifically, the base impact value is computed as
\begin{equation}
X = \frac{x_m}{U^{1/\alpha}},
\end{equation}
where $x_m > 0$ is the minimum scale parameter, $\alpha > 0$ is the Pareto shape parameter, and $U \sim \mathcal{U}(0,1)$ is a deterministic pseudo-random variate generated per run. This formulation preserves the heavy-tailed behavior of Pareto distributions while ensuring reproducibility across experiments. Now, to incorporate the effect of integrity ($I$) and availability ($A$) compromise, the base Pareto variate is multiplied by a penalty factor $\pi(I,A)$ derived from the compromise state of the device:
\begin{equation}
\tilde{X} = \pi(I,A) \cdot X.
\end{equation}

The penalty function $\pi(I,A)$ is defined as:
\begin{equation}
\pi(I,A) =
\begin{cases}
1.0, & (I,A) = (1,1), \\
1.6, & (I,A) = (0,1), \\
1.9, & (I,A) = (1,0), \\
2.9, & (I,A) = (0,0).
\end{cases}
\end{equation}

Thus, a fully uncompromised device $(I,A)=(1,1)$ incurs no additional penalty beyond the base Pareto impact, while partial or full compromise increases the contribution proportionally. In particular, loss of availability or integrity independently amplifies impact, and simultaneous loss of both results in an almost threefold increase relative to the safe case.

\begin{table}[h]
\centering
\caption{Vulnerability Mapping Across Deployment Scenarios I, II, III and IV. }
\label{tab:mapping_consolidated}
\footnotesize
\begin{tabular}{|l|l|l|l|l|l|}
\hline
\textbf{Device ID} & \textbf{Device Type} & \textbf{I} & \textbf{II} & \textbf{III}  & \textbf{IV} \\
\hline
DEV01 & Inverter        & v1  & v1  & v1 & v1, v2, v3  \\
DEV02 & Inverter        & v2  & v1  & v1 & v1, v2, v3 \\
DEV03 & Inverter        & v3  & v1  & v1 & v1, v2, v3 \\
DEV04 & RTAC            & v4  & v2  & v2 & r1, r2, r3\\
DEV05 & Switch          & v5  & v3  & v3 & s4\\
DEV06 & Switch          & v6  & v3  & v3 & s4\\
DEV07 & IED             & v7  & v4  & v1 & i1, i2, i3 \\
DEV08 & IED             & v8  & v4  & v4 & i1, i2, i3\\
DEV09 & IED             & v9  & v4  & v4 & i1, i2, i3\\
DEV10 & HMI             & v10 & v5  & v5 & h1, h2, h3\\
DEV11 & Firewall        & v11 & v6  & v5 & f1, f2, f3\\
DEV12 & Router          & v12 & v7  & v6 & ro1, ro2, ro3\\
DEV13 & Battery/BESS    & v13 & v8  & v8 & b1, b2, b3 \\
DEV14 & Battery/BESS    & v14 & v8  & v8 & b1, b2, b3 \\
DEV15 & Server          & v15 & v9  & v9 & v14\\
DEV16 & Workstation     & v16 & v10 & v10 & v15 \\
\hline
\end{tabular}\vspace{-0.15in}
\end{table}

\begin{table*}[t]
\centering
\caption{Comparison of different schemes under different experiment scenarios/groups}
\label{tab:group_abcdef_comparison}
\footnotesize
\begin{tabular}{|l|l|c|c|c|c|c|}
\hline
\textbf{Scenarios} & \textbf{Metrics} 
& \textbf{Group A } & \textbf{Group B } 
& \textbf{Group C } & \textbf{Group D } & \textbf{Group E} \\
\textbf{} & \textbf{} 
& \textbf{(10 runs) } & \textbf{(10 runs) } 
& \textbf{(1 run) } & \textbf{(100 runs) } & \textbf{(100 runs)} \\
\hline
\multirow{4}{*}{(I) Multi-vendor} 
 & Percentile (GWABA) & 99.72 & 99.96 & 100.00 & 98.10 & 99.88 \\
 & Percentile (Random)   & 83.79 & 86.68 & 95.81 & 85.11 & 86.79  \\

 & \#Co-simulations  & 5.00  & 6.90  & 6.00 & 5.41 & 6.87 \\
 & Total Num. of Vulnerability Chains  & 8356  & 9184  & 4224 & 8356 & 9184 \\
\hline
\multirow{4}{*}{(II) Single Vendor}
 & Percentile (GWABA)  & 99.91 & 99.91 & 100.00 & 98.24 & 99.94 \\
 & Percentile (Random)       & 86.56 & 80.91 & 91.35 & 86.69 & 87.32 \\

 & \#Co-simulations  & 6.00  & 6.40  & 6.00 & 6.40 & 7.33 \\
 & Total Num. of Vulnerability Chains  & 3240  & 6176  & 8736 & 3240 & 6176 \\
\hline
\multirow{4}{*}{(III) Shared Vulnerability}
 & Percentile (GWABA) & 99.46 & 99.92 & 100.00 & 97.34 & 99.88 \\
 & Percentile (Random)       & 89.65 & 85.19 & 91.00 & 84.84 & 85.15 \\

 & \#Co-simulations  & 5.40  & 6.00  & 6.00 & 6.03 & 6.40 \\
 & Total Num. of Vulnerability Chains  & 5732  & 6816  & 6064 & 5732 & 6816 \\
\hline
\multirow{4}{*}{(IV) Multi-vulnerability}
 & Percentile (GWABA)  & 99.99 & 99.99 & -- & 99.95 & 99.95 \\
 & Percentile (Random)       & 87.07 & 89.00 & -- & 88.77 & 88.00 \\

 & \#Co-simulations  & 6.50  & 6.20 & -- & 7.30 & 7.15 \\
 & Total Num. of Vulnerability Chains  & 140310 & 490704 & -- & 5329664 & 1337184 \\
\hline
\end{tabular}
\end{table*}

\subsection{Baseline Schemes}
To evaluate the effectiveness and efficiency of our GWABA algorithm, we adopt two baseline schemes. The first is an \textbf{Exhaustive Search} scheme to find the optimal vulnerability chain. It enumerates all feasible vulnerability chains up to the maximum depth $N$, calls the co-simulation for each chain to get its physical impact and derive its risk score, and eventually selects the chain with the highest risk score. This scheme can find the true optimal, but has very high computation cost. The second is a \textbf{Random Sampling} scheme. It use the same number of co-simulation calls as our proposed GWABA algorithm, but samples feasible chains uniformly at random, instead of using the greedy path construction and acute back-off ideas of our algorithm. Since this approach does not exploit structural properties of the graph or apply guided exploration, it serves as a cost-equivalent lower-bound benchmark for evaluating the benefit of our structured, guided search. We do not compare with any algorithm from the literature because we have not seen any that addresses the same problem as ours.



\subsection{Metrics}

To evaluate the effectiveness of our algorithm to find the optimal vulnerability chain, we calculate the Percentile of the risk score of the best chain found by algorithm among the risk scores of all the feasible chains (which are obtained by the Exhaustive Search scheme) using Equation \ref{eq:parcentile}:
\begin{equation}
\text{Pct}(P^*) = 100 \times \frac{|\{P \in \mathcal{C} : S(P) \leq S(P^*)\}|}{|\mathcal{C}|}
\label{eq:parcentile}
\end{equation}
Here, $P^*$ denotes the resultant riskiest vulnerability chain from the GWABA algorithm, $\mathcal{C}$ is the set of all evaluated feasible vulnerability chains from exhaustive search, and $S(P)$ represents the cumulative risk score of chain $P$. 
This metric provides an interpretable measure of how close the algorithm’s output is to the true optimal. For example, a percentile of $99\%$ indicates that the identified chain has higher risk than $99\%$ of all chains, hence very close to the true optimal. 

The second metric is the number of times that the cyber-physical co-simulation is called. Since co-simulation is the biggest component of execution time in the simulation, we use it to measure the time overhead. Note that this number is always the same for GWABA and Random Sampling, according to how Random Sampling is defined. The third metric is the total number of vulnerability chains in the group/scenario. It is actually equal to the number of co-simulations run in the Exhaustive Search scheme. Thus, comparing the second and third metrics, we can see the efficiency of our GWABA algorithm in saving computation cost.

\subsection{Results}

Table \ref{tab:group_abcdef_comparison} shows the results. 
In Group A, our algorithm achieved percentiles ranging from 99.46 to 99.99 across all scenarios, which means its result is very close to the true optimal. 
Moreover, the algorithm required only approximately 5–6 OpenDSS co-simulation evaluations per run, as opposed to the thousands that would be necessary under exhaustive search, demonstrating its high computational efficiency. Conversely, random sampling achieves percentiles ranging only from 83.79 to 89.65 for Group A. This indicates that, under the same co-simulation cost (i.e., equivalent computational complexity), randomly sampled chains fail to consistently identify high-risk paths. Furthermore, the GWABA algorithm attains a 99.99 percentile in Scenario IV (Multi-vulnerability -\textit{Entire device not compromised}), indicating that it is particularly effective in more complex systems where devices are associated with more vulnerabilities. This suggests that our algorithm scales well with increasing system complexity and remains highly capable of identifying near-optimal high-risk chains even in densely expanded search spaces. This observation is further supported by the Group B results, which demonstrate even higher percentiles as the VRG complexity increases, specifically due to a larger number of feasible chains arising from initiating compromise at the Server/Workstation in the control center rather than the HMI in the DER site.


Due to the substantial time required for percentile computation (which needs to run the exhaustive search) using Typhoon HIL (approximately four days for a single run of Scenario I and eight days for Scenario II) we were able to complete only one run per scenario for Group C. For that run, our algorithm successfully identified the optimal chain, achieving perfect alignment with the true best.

For Scenarios I–III (\textit{Entire Device Compromised}), Groups D and E (Pareto-based impact approximation) exhibited results consistent with Groups A and B, despite the increased number of vulnerabilities assigned per device. This is because, under the entire-device-compromised assumption, exploitation of any single vulnerability on a device renders the device fully compromised. Consequently, additional vulnerabilities on the same device do not increase the number of unique feasible chains, nor do they alter the chain exploration behavior of the search algorithm. 

In Scenario IV (i.e., device not fully compromised upon single vulnerability exploitation), although the algorithmic performance remains consistent with Groups A and B, the total number of feasible chains is significantly higher in Group D compared to Group E. This increase arises from the modified vulnerability distribution: the Server and Workstation are assigned only one vulnerability each according to Table \ref{tab:mapping_consolidated} (as their compromise does not directly induce physical DER impact but primarily influences chain selection within GWABA), whereas each HMI is assigned four distinct vulnerabilities.
The same physical HMI can be revisited via different vulnerabilities. Consequently, additional vulnerability assignments expand the combinatorial path space, leading to a larger feasible chain set compared to the entire-device-compromised assumption. 

Across all configurations, our algorithm achieves near-optimal results by exploring only a negligible fraction of possible paths. It consistently surpasses Random Sampling in effectiveness, while operating at the same cost as measured by the number of cyber-physical co-simulations. 



\section{Conclusion}\label{sec:conclusion}

This work presented CAMERA, a framework of cyber risk analysis for DERs that integrates vulnerability-based cyber threat modeling, a GWABA algorithm for efficient but effective attack path search, and power grid simulation for assessing the physical impact of attacks. Experimental results showed that it consistently identifies near-optimal vulnerability chains while evaluating less than 0.005\% of the total search space. 
Our framework provides a scalable and practical approach for DER cybersecurity risk assessment.

Our solution can provide practical guidance for security defense. For example, the GWABA algorithm can be run multiple times to find multiple high-risk vulnerability chains that could lead to real-world attacks. Frequently appearing vulnerabilities in these chains can be identified as high-risk ones, and security operators can patch or remediate them with higher priority.

\section{ACKNOWLEDGMENTS}\label{sec:acknowledgements}
This work was supported in part by the NSF under Award \#2113903 and by the Center for Infrastructure Trustworthiness in Energy Systems (CITES). Sandia National Laboratories is a multimission laboratory managed and operated by National Technology and Engineering Solutions of Sandia, LLC., a wholly owned subsidiary of Honeywell International, Inc., for the U.S. Department of Energy’s National Nuclear Security Administration under contract DE-NA0003525. This article describes objective technical results and analysis. Any subjective views or opinions that might be expressed in the article do not necessarily represent the views of the U.S. Department of Energy or the United States Government. This work was supported through
contract CR-100043-23-51577 with the U.S. Department of Energy.


\bibliographystyle{IEEEtran}
\bibliography{refs}   

\end{document}